\documentclass[preprint,12pt]{elsarticle}

\usepackage{amsmath}
\usepackage{amssymb}
\usepackage{graphicx}
\usepackage{booktabs}
\usepackage{tabularx}
\usepackage{siunitx}
\usepackage[colorlinks=true,linkcolor=blue,citecolor=blue,urlcolor=blue]{hyperref}

\journal{Nuclear Instruments and Methods in Physics Research A}

\newcommand{\nb}{Nb$_3$Sn}
\newcommand{\xg}{E_\gamma}
\newcommand{\ee}{E_e}
\newcommand{\frev}{f_\mathrm{rev}}
\newcommand{\sigmaT}{\sigma_\mathrm{T}}
\newcommand{\Nph}{N_\mathrm{ph}}
\newcommand{\Ne}{N_e}

\makeatletter
\def\ps@pprintTitle{\let\@oddhead\@empty\let\@evenhead\@empty\def\@oddfoot{}\let\@evenfoot\@oddfoot}
\makeatother

\begin{document}

\begin{frontmatter}

\title{LWFA-fed Compton X-ray Source Based on a Dual-Energy Accumulator Ring
       with Cryocooled \nb{} Twin-Axis Cavities\tnoteref{tnote1}}
\tnotetext[tnote1]{Submitted to Nuclear Instruments and Methods in Physics Research A as part of the proceedings of the 2026 Advanced Accelerator Concepts Workshop (AAC 2026).}

\author[odu]{Andrei Seryi}
\address[odu]{Old Dominion University, Norfolk, VA 23529, USA}

\begin{abstract}
We present a conceptual design for a compact Compton X-ray source
whose primary target is the water-window range (2.3--4.4~nm, 280--540~eV),
with a natural upgrade path to hard X-rays.
The source combines three technologies: laser-wakefield acceleration~(LWFA)
for top-up injection of sub-MeV electrons, a dual-energy accumulator ring with
energy recovery, and cryocooled \nb{} twin-axis superconducting RF~(SRF) cavities
operating at 4~K.
LWFA is operated deliberately in the high-density, weakly relativistic regime
($n_e\sim10^{19}$--$10^{20}$~cm$^{-3}$, $a_0\sim1$) to deliver electrons of
$\sim$0.2~MeV (2D PIC simulations are presented), maximizing the energy-recovery ratio
$R=E_\mathrm{top}/E_\mathrm{inject}\approx15$.
After acceleration to 3~MeV, the electrons collide with 600~nm photons stored in a
high-finesse optical cavity, producing 386~eV (3.2~nm) photons by exact
inverse-Compton kinematics.
We estimate a flux of $10^{13}$--$2\times10^{16}$~ph/s (0.6~mW--1.2~W), identify the
dominant uncertainties --- ring current, residual-gas lifetime, and collimation of
non-captured electrons --- and discuss an upgrade to 20--100~keV photons by adding
SRF cells (40--56~MeV), compared with ThomX, MuCLS and commercial compact sources.
We suggest a staged development plan, starting from a demonstrator based on the existing single-cell dual-axis \nb{} cavity
with 1--1.5~MeV electrons, and present 2D particle-in-cell simulations of the low-energy injector.
\end{abstract}


\end{frontmatter}

\section{Introduction}
\label{sec:intro}

Soft X-rays in the water window (2.3--4.4~nm, 280--540~eV), where carbon absorbs and
oxygen (water) is transparent, enable high-contrast imaging of biological material in
its native state, NEXAFS spectroscopy, and studies of ultrafast dynamics~\cite{Chao2005,Attwood2017}.
Present sources are large facilities (synchrotrons, FELs) or laboratory
high-harmonic and laser-plasma sources of low average power
(nW to $\mu$W scale).
Compact Compton (inverse Thomson) sources provide quasi-monochromatic, tunable
X-rays at room-scale footprint, but existing machines operate at 10--100~keV
(e.g.\ ThomX~\cite{ThomX2025}, MuCLS~\cite{Eggl2016}, and commercial
sources~\cite{Lyncean2015,Lyncean2017}); none targets the soft X-ray / water-window regime.

This paper develops a concept, presented at the 2026 Advanced Accelerator Concepts
Workshop, that targets this gap with a lab-scale source aimed at
the mW--W average-power range. The concept had several motivations:
a compact light source suited to the ODU Center for Accelerator Science (CAS);
maximal reliance on existing ODU--JLab expertise and technology;
low electron energy ($<$10~MeV), which simplifies radiation shielding and is
well suited to a university environment; and a natural upgrade path to hard X-rays
by adding SRF cells (Sec.~\ref{sec:hxr}).
The initial idea originated in March 2026; design notes and the calculator code are
available at~\cite{Repo}.

\subsection{Heritage}
The concept evolves from earlier schemes. A 2013 patent
application~\cite{Patent2013} proposed X-ray generation with an energy-recovery
linac based on dual-axis cavities, in which the accelerating mode and higher-order modes
are decoupled by tuning the sizes of individual cells.
This was developed theoretically~\cite{Ainsworth2016} and experimentally, with a
copper prototype of a 7-cell dual-axis cavity~\cite{Konoplev2017}; the UK work was limited to copper and aluminium models.
Two US Particle Accelerator School (USPAS) mini-projects then combined
laser-plasma injection with ring or recirculating geometries:
a compact ring-based X-ray source with on-orbit, on-energy laser-plasma
injection (USPAS 2016)~\cite{Turner2016}, and a recirculating FFA-ERL-based 13.5~nm FEL
with on-orbit laser-plasma injection and energy recovery (USPAS 2023)~\cite{Tiwari2024}.
Course materials are at~\cite{UnifyingPhysics}.
The present design adds cryocooled \nb{}-coated twin-axis cavities, for which
first coating results on a twin-axis cavity were obtained at ODU/JLab~\cite{Tiskumara2021}.

\section{Concept Overview}
\label{sec:concept}

\begin{figure*}[t]
\centering
\includegraphics[width=0.75\textwidth,]{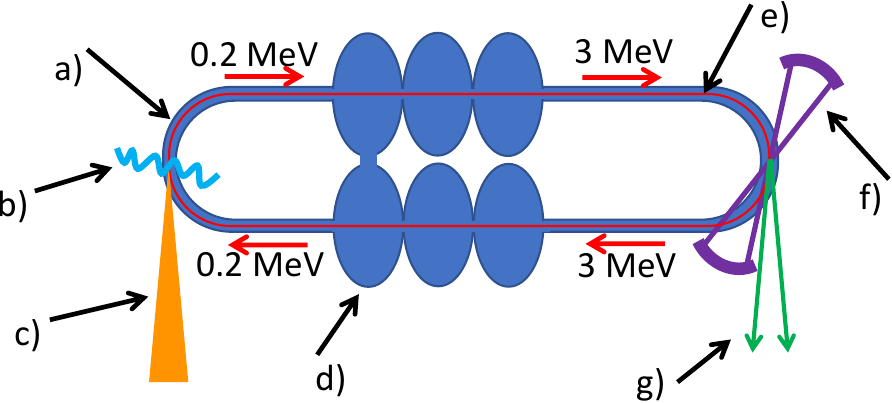}
\caption{Schematic of the LWFA-fed Compton source: (a)~dual-energy accumulator ring;
(b)~pulsed high-density gas jet (LWFA injector); (c)~LWFA drive laser pulse;
(d)~\nb{} twin-axis SRF cavities (top axis accelerates 0.2$\to$3~MeV, bottom axis
decelerates 3$\to$0.2~MeV); (e)~3~MeV beam transport to the interaction region;
(f)~mirrors of the high-finesse Compton laser cavity; (g)~Compton-scattered X-rays
($\sim$3~nm).}
\label{fig:concept}
\end{figure*}

The source is shown schematically in Fig.~\ref{fig:concept}.
A pulsed LWFA injector, driven by a 35~mJ, 35~fs laser, accelerates
electrons to $\sim$0.2~MeV in a short, high-density gas jet.
These sub-relativistic bunches are captured by the first cell of a three-cell
twin-axis \nb{} SRF structure designed with a low-$\beta$ first cell
(cell length matched to $\beta\approx0.70$); the second and third cells have standard $\beta\approx1$ geometry.
One axis accelerates the beam by $\sim$1~MeV per cell to 3~MeV. The beam then circulates in a
compact accumulator ring and passes through the interaction point (IP) of a
high-finesse optical cavity storing $\lambda_\mathrm{laser}\approx600$~nm photons,
producing Compton X-rays near 3~nm.
After the IP the spent beam returns to the second axis of the structure, where the RF phase
is decelerating, and gives its energy back to the cavity field, down to the injection energy.
The two energies, 0.2~MeV and 3~MeV, in a single cryomodule motivate the
``dual-energy'' designation; net RF power is required only for cavity and beam losses,
not for the full beam energy.

Two cavity options exist: one RF bridge for the entire three-cell structure, or
individual dual-axis cells each with its own RF bridge, as demonstrated in
prototypes~\cite{Konoplev2017,Tiskumara2021}.
The ERL principle~\cite{Gruner2002} is thus applied in a storage-ring geometry, so that
current builds up through LWFA top-up injection over many turns until the
beam-lifetime limit is reached.

\section{Compton Photon Energy}
\label{sec:compton}

For head-on scattering of an electron (Lorentz factor $\gamma$, velocity $\beta c$)
by a photon of energy $E_\mathrm{laser}$, the exact scattered photon energy is~\cite{Kim2009}
\begin{equation}
  \xg=\frac{E_\mathrm{laser}(1+\beta)^2\gamma^2}
           {1+E_\mathrm{laser}(1+\beta)\gamma/m_ec^2},
  \label{eq:compton}
\end{equation}
which reduces to $4\gamma^2E_\mathrm{laser}$ in the Thomson limit.
For a 3~MeV electron ($\gamma=6.871$, $\beta=0.9894$) and a 600~nm
laser ($E_\mathrm{laser}=2.066$~eV), Eq.~\eqref{eq:compton} gives
\begin{equation}
  \xg=386.1~\mathrm{eV}\quad\Leftrightarrow\quad\lambda_\gamma=3.21~\mathrm{nm},
\end{equation}
inside the water window. Quantum recoil is below 0.2\%.
Exactly 3~nm (413~eV) requires $\ee\approx3.16$~MeV, i.e.\ 5\% higher,
so the wavelength is tunable across the window through the electron energy.

\section{Accumulator Ring and SRF Cavities}
\label{sec:ring}

\subsection{Ring size}
At 3~MeV the rigidity is $B\rho=0.0116$~T\,m; at $B=1.5$~T the bend radius is
$\rho=7.7$~mm, so a ring circumference $C\sim1$--3~m is feasible.
Because the beam is at 0.2~MeV ($\beta=0.70$) in the injection arc and at 3~MeV ($\beta=0.99$) in the arc with the IP,
the revolution time is the sum of the two transit times.
Assuming $C=2$~m with half of the orbit at each energy,
$T_\mathrm{rev}\approx(1\,\mathrm{m}/0.70+1\,\mathrm{m}/0.99)/c\approx8.2$~ns, i.e.\ $\frev\approx122$~MHz
(for comparison, $\beta c/C=148$~MHz if the whole ring were at 3~MeV).
In the dual-energy scheme the bunch passes the two axes of the cavity half an RF period apart,
so each of the two arcs must take a half-odd number of RF periods, $(n+\tfrac12)T_\mathrm{RF}$ and $(m+\tfrac12)T_\mathrm{RF}$,
and the total is an integer harmonic $h=n+m+1$ of the SRF frequency $f_\mathrm{RF}$ (e.g.\ 1.3 or 1.5~GHz), with
no requirement on its parity. The lengths of the two arcs will be adjusted to satisfy these conditions, which
fixes the circumference and $\frev=f_\mathrm{RF}/h$.
The synchrotron-radiation loss is $U_0\approx2$~eV per turn, negligible;
intrabeam scattering~(IBS) and Compton recoil are the real limits.
For scale, ThomX (50~MeV, 0.4~T) has a bend radius of $\sim$37~cm and an 18~m ring~\cite{ThomX2025}.
At $I=1$~A the stored population is
\begin{equation}
  \Ne=\frac{I}{e\,\frev}\approx5\times10^{10}.
  \label{eq:Ne}
\end{equation}
Ampere-scale current is the most ambitious hypothesis (Sec.~\ref{sec:discussion});
$I=100$~mA is taken as a conservative baseline.

\subsection{Twin-axis \nb{} cavities}
A twin-axis cavity has two beam apertures in one superconducting structure:
three cells give $+1$~MeV per cell on one axis ($+3$~MeV in total) and
$-1$~MeV per cell on the other, so that the net RF power is the
cavity plus beam loss.
\nb{} operates at 4~K, allowing cryocooler cooling without liquid helium;
$Q_0\gtrsim10^{10}$ and gradients of 15--20~MV/m have been demonstrated in single-cell
\nb{} cavities~\cite{Posen2021}, above the 1~MeV per cell (approximately 10~MV/m) needed here.
The first cell is shortened for $\beta\approx0.70$ so that
velocity mismatch at injection is handled by the cavity itself.
Twin-axis (dual-axis) cavities were developed at Oxford/Lancaster~\cite{Ainsworth2016,Konoplev2017} and at ODU/JLab~\cite{DeSilva2016,Tiskumara2021}.
The Oxford/Lancaster work was limited to copper and aluminium models, whereas all niobium and \nb{} twin-axis cavities, including the \nb{} coating, were produced and studied at ODU/JLab.

\section{LWFA Injector at Sub-MeV Energy}
\label{sec:lwfa}

\subsection{Operating regime}
Modern LWFA reaches GeV-class energies at $n_e\sim10^{17}$--$10^{18}$~cm$^{-3}$ and
$>$10~TW~\cite{Leemans2006,Gonsalves2019}. Here the regime is the opposite:
high density, low laser energy, and a very short plasma.
A 35~mJ, 35~fs pulse ($P\approx1$~TW) focused to $w_0\approx3$--5~\si{\micro\meter}
gives $I\sim10^{18}$~W/cm$^2$ and $a_0\approx1$--1.3.
At $n_e\sim10^{19}$--$10^{20}$~cm$^{-3}$,
$\lambda_p\approx1$--10~\si{\micro\meter}, the wave-breaking field is $E_\mathrm{WB}\approx3$--10~GV/m,
and the phase-velocity Lorentz factor $\gamma_\phi=\sqrt{n_\mathrm{cr}/n_e}\approx4$--13.
The high-density, self-modulated regime is that of the early LWFA experiments~\cite{Modena1995,Malka2002},
which used much higher laser energy (of order 1~J) and gave broad, quasi-thermal
spectra extending to tens or hundreds of MeV. The sub-MeV electrons needed here belong to the low-energy
part of such spectra; whether a 35~mJ driver yields a usable sub-MeV population was studied here with
2D PIC simulations (Sec.~\ref{sec:spectrum}).
The plasma is a short ($\ell\lesssim100~\si{\micro\meter}$, sub-mm gas jet) so that the electrons leave before dephasing;
the simulations below show that the output spectrum is set by the density, the extraction length and the exit ramp rather than by $\gamma_\phi$.

\subsection{Low-energy electrons from 2D PIC simulations}
\label{sec:spectrum}
\begin{figure}[t]
\centering
\includegraphics[width=\textwidth]{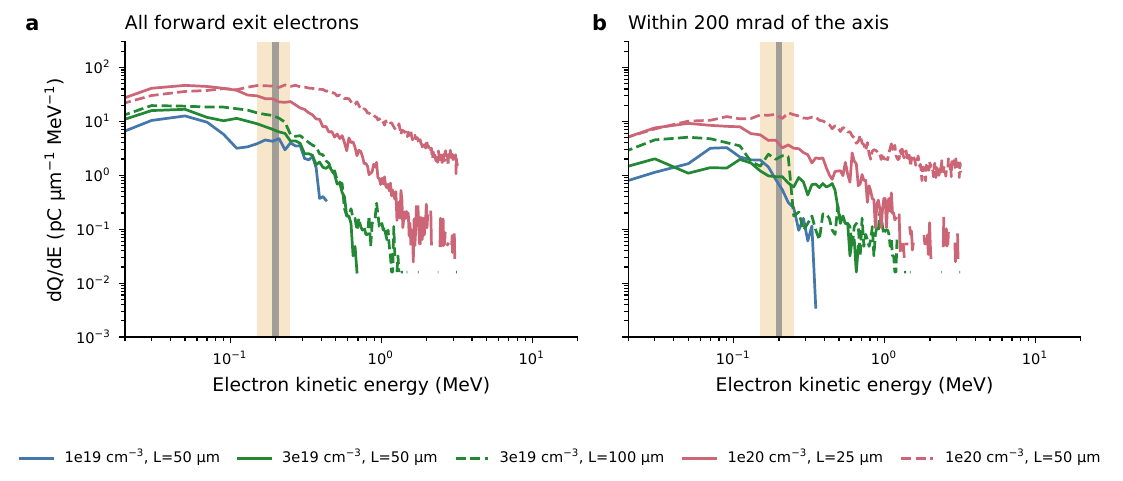}
\caption{Simulated (2D EPOCH) spectra of electrons crossing the exit probe, as charge per \si{\micro\meter} of slab depth: (a)~all forward electrons,
(b)~within 200~mrad of the axis. Grey band: $\pm5\%$ window around 0.2~MeV; orange band: 0.15--0.25~MeV.
Plasma density and plateau length $L$ are given in the legend.}
\label{fig:spectrum}
\end{figure}

\begin{figure}[t]
\centering
\includegraphics[width=\textwidth]{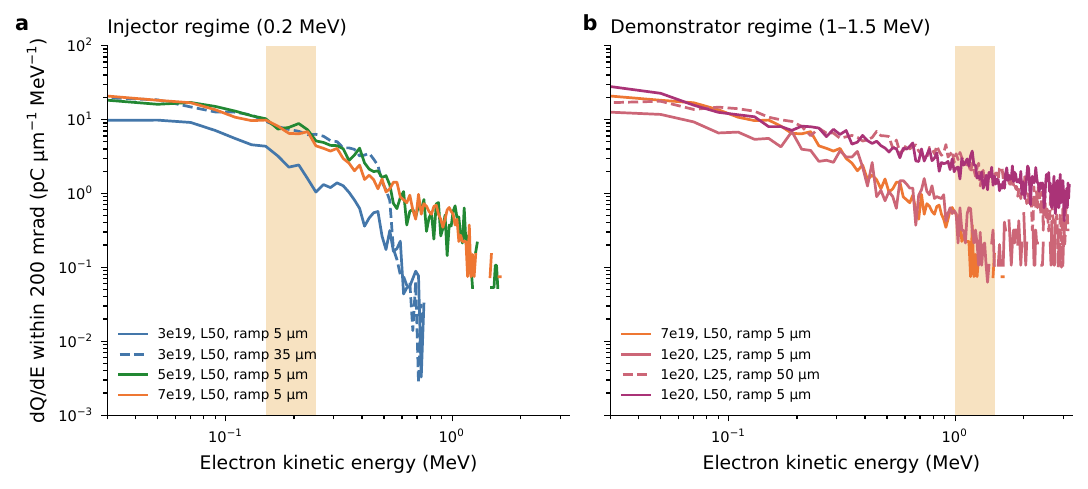}
\caption{Spectra of electrons within 200~mrad of the axis from the second series of 2D EPOCH runs (400~fs after the laser leaves the plasma): (a)~injector regime, band 0.15--0.25~MeV;
(b)~demonstrator regime, band 1--1.5~MeV. Density, plateau length $L$ and exit-ramp length are given in the legend; the spectra are tabulated up to 3.2~MeV.}
\label{fig:spectrum2}
\end{figure}

The spectra of Ref.~\cite{Malka2002} ($n_e=2.5\times10^{19}$ and $6\times10^{19}$~cm$^{-3}$, $\sim$1~J laser)
are broad, with an effective temperature of 18~MeV, but they were not measured below a few MeV and the laser was
about 30 times more energetic than ours. Because the spectrum of a 35~mJ driver in this regime has not been measured, 2D EPOCH (v4.20) particle-in-cell simulations were run
for 800~nm, $a_0=1.2$, $w_0=4.5~\si{\micro\meter}$, 35~fs pulses in hydrogen plasma with 5~\si{\micro\meter} ramps,
scanning $n_e=10^{19}$, $3\times10^{19}$, $10^{20}$~cm$^{-3}$ and plateau lengths $L=25$, 50, 100~\si{\micro\meter}.
Electrons were recorded at a probe 5~\si{\micro\meter} behind the plasma (Fig.~\ref{fig:spectrum}; the second series is shown in Fig.~\ref{fig:spectrum2} and Table~\ref{tab:runs}). Main findings:
\begin{itemize}
\item No robust self-injection occurs at $n_e\le3\times10^{19}$~cm$^{-3}$ (a follow-up series with finer scans shows weak injection, $\sim$0.1~pC/\si{\micro\meter} above 1~MeV,
from $5\times10^{19}$~cm$^{-3}$ at $L=50$~\si{\micro\meter}, and clear injection, $\gtrsim1$~pC/\si{\micro\meter}, only at $10^{20}$~cm$^{-3}$),
The maximum energy at $10^{20}$~cm$^{-3}$ is 7--12.5~MeV for $L=25$~\si{\micro\meter} (depending on the exit ramp), 9--10.7~MeV for $L=35$--50~\si{\micro\meter} and 18.5~MeV for $L=100$~\si{\micro\meter}.
The threshold moves down with laser amplitude: at $a_0=1.5$ weak injection already appears at $3\times10^{19}$~cm$^{-3}$.
\item At $n_e\le3\times10^{19}$~cm$^{-3}$ the sub-MeV electrons are a quasi-thermal tail of heated plasma electrons,
with an effective temperature of $T\approx0.1$--0.2~MeV (0.4~MeV at $10^{20}$~cm$^{-3}$), growing with the exit-ramp length and depending on resolution, far below the 18~MeV of Ref.~\cite{Malka2002}.
\item The fraction $f$ of electrons above 0.1~MeV that lie at 0.19--0.21~MeV is 7.5--9.4\% at $n_e\le3\times10^{19}$~cm$^{-3}$
and 5.4, 2.4, 0.5\% at $10^{20}$~cm$^{-3}$ ($L=25$, 50, 100~\si{\micro\meter}); in the follow-up series 6--10\% at $\le7\times10^{19}$ and 3--5\% at $10^{20}$~cm$^{-3}$ for $L=25$--50~\si{\micro\meter}.
\item The 0.15--0.3~MeV electrons are nearly isotropic (rms angle 340--800~mrad at $3\times10^{19}$--$10^{20}$~cm$^{-3}$,
70--300~mrad at $10^{19}$), so the geometric acceptance of the capture optics, and not the shape of the spectrum, limits the captured fraction.
\item The 0.2~MeV yield is strongest at $5$--$7\times10^{19}$~cm$^{-3}$ ($\sim$11--13~pC in 3D in the 0.19--0.21~MeV window, $f\approx0.07$)
with little MeV charge to collimate; this is the best candidate operating point for the 0.2~MeV injector (Fig.~\ref{fig:spectrum2}a). It is very sensitive to $a_0$ (7 times more charge from $a_0=1.0$ to 1.2).
\item A longer exit ramp (35--50~\si{\micro\meter} instead of 5) makes the beam more forward (350--390 instead of 520~mrad) and raises the 0.2~MeV cone charge about four times at $3\times10^{19}$~cm$^{-3}$
(to 2.0--2.3~pC), a design handle for the gas jet; at $10^{20}$~cm$^{-3}$ it also adds MeV charge.
\item The charge within $\pm200$~mrad in the 0.19--0.21~MeV window (5~\si{\micro\meter} exit ramp) is 0.02--0.04~pC at $n_e=10^{19}$~cm$^{-3}$, 0.02--0.5~pC at $3\times10^{19}$~cm$^{-3}$,
0.4--0.8~pC at $10^{20}$~cm$^{-3}$ with $L=25$~\si{\micro\meter}, and 3.2~pC at $10^{20}$~cm$^{-3}$ with $L=50$~\si{\micro\meter}, per shot.
These numbers are 2D estimates (charge is obtained by assigning the transverse size as the longitudinal width of the 2D slab)
and good to an order of magnitude only; the angular numbers have statistical scatter of up to a factor of 3.
Resolution matters near threshold: at $3\times10^{19}$~cm$^{-3}$, $L=50$~\si{\micro\meter}, the grid $\lambda/30$ gives $\sim$2.5 times more charge (late emission from the oscillating wake)
than $\lambda/20$ and $\lambda/40$, which agree with each other, so absolute charges there are uncertain by this factor;
the fraction $f$ and the angles are robust. At $10^{20}$~cm$^{-3}$ the 0.2~MeV results agree within 20\%, but the MeV charge is uncertain by 2--3 times.
\end{itemize}
The injector therefore behaves as a \emph{low-energy electron source}, not as a bunch-injecting LWFA, at $n_e\lesssim3\times10^{19}$~cm$^{-3}$,
and as a true injector near $10^{20}$~cm$^{-3}$ where most of the charge is at MeV energies and must be removed by collimation
(Sec.~\ref{sec:collimation}). Since the energy spread is conserved in absolute terms during acceleration, a window of
$\pm5\%$ (20~keV) at 0.2~MeV is likely too narrow: the simulated spectra are flat below $\sim$0.3~MeV, and the charge within $\pm200$~mrad in a $\pm50$~keV window is
5--6 times larger than in the $\pm10$~keV ($\pm5\%$) window, i.e.\ 3--16~pC per shot for the cases of Table~\ref{tab:runs}.
The acceptance must ultimately come from tracking through the first SRF cell and the ring.

\begin{table}[t]
\centering
\caption{Representative 2D EPOCH cases ($a_0=1.2$; $L$ is the plateau length). $Q$: charge per shot within 200~mrad
(3D estimate, uncertain by a factor 2--3); $f$: fraction of electrons above 0.1~MeV in 0.19--0.21~MeV; rms angle at 0.2~MeV.}
\label{tab:runs}
\scriptsize
\setlength{\tabcolsep}{3pt}
\begin{tabular}{ccccccccc}
\toprule
$n_e$ & $L$ & ramp & $E_\mathrm{max}$ & $f$ & angle & $Q$, $\pm$10~keV & $Q$, $\pm$50~keV & $Q$, 1--1.5~MeV\\
(cm$^{-3}$) & (\si{\micro\meter}) & (\si{\micro\meter}) & (MeV) & & (mrad) & (pC) & (pC) & (pC)\\
\midrule
$3\times10^{19}$ & 50 & 5 & 0.8 & 0.073 & 520 & 0.5 & 3.0 & 0\\
$3\times10^{19}$ & 50 & 35 & 0.8 & 0.065 & 390 & 2.0 & 9.1 & 0\\
$5\times10^{19}$ & 50 & 5 & 2.2 & 0.072 & 560 & 1.5 & 7.4 & 0.1\\
$7\times10^{19}$ & 50 & 5 & 6.5 & 0.067 & 600 & 1.7 & 7.8 & 0.1\\
$10^{20}$ & 25 & 5 & 6.9 & 0.051 & 620 & 0.8 & 2.9 & 0.4\\
$10^{20}$ & 25 & 50 & 12.5 & 0.035 & 590 & 3.1 & 15.9 & 10.6\\
$10^{20}$ & 50 & 5 & 10.7 & 0.032 & 630 & 2.4 & 11.2 & 4.8\\
\bottomrule
\end{tabular}
\end{table}

\subsection{On-orbit injection and emittance}
Because the beam is injected on orbit at low energy and accelerated in the same
structure, the ring has two very different regions.
The normalized emittance is conserved under acceleration, so the geometric
emittance scales as $1/(\beta\gamma)$; with $\beta\gamma=0.97$ at 0.2~MeV and 6.80 at 3~MeV
it is reduced by a factor of $\sim7$ between the injection side and the 3~MeV side.
This has two natural advantages: the laser collides with a beam of much lower emittance,
which allows smaller spots at the IP (by $\sim\sqrt7\approx2.6$ at equal $\beta^*$),
while the capture of LWFA electrons happens where the emittance is large,
which increases the capture efficiency.

\subsection{Injection energy and energy-recovery ratio}
The energy-recovery ratio $R\equiv E_\mathrm{top}/E_\mathrm{inject}$ should be as large as possible,
with $E_\mathrm{top}=3$~MeV fixed by the wavelength. A large $R$ combines two benefits: at low energy
the electrons are easy to produce (a modest laser and a plasma of a few tens of \si{\micro\meter}) and the large geometric emittance eases capture,
while after acceleration the same beam is much smaller and more collimated (geometric emittance falls as $1/\beta\gamma$),
which allows a small spot at the collision and a high Compton flux. Energy recovery makes this affordable, since only the cavity and beam losses, and not the
full beam power, have to be supplied by the RF system.
The lower limit on $E_\mathrm{inject}$ comes from transport and capture, not from plasma physics:
at 0.1~MeV ($\beta=0.55$) the divergence is too large for solenoid capture, and below
$\sim$0.1~MeV electrons are hard to distinguish from the plasma background.
Table~\ref{tab:R} summarizes the trade-off; 0.2~MeV ($R=15$, $\beta=0.70$) is the practical sweet spot,
and 0.15~MeV ($R=20$) may be feasible with strong solenoid capture.

\begin{table}[t]
\centering
\caption{Energy-recovery ratio vs.\ injection energy ($E_\mathrm{top}=3$~MeV).}
\label{tab:R}
\begin{tabular}{ccccl}
\toprule
$E_\mathrm{inject}$ (MeV) & $\gamma$ & $\beta$ & $R$ & Comment\\
\midrule
0.10 & 1.20 & 0.548 & 30 & capture unworkable\\
0.15 & 1.29 & 0.635 & 20 & aggressive\\
\textbf{0.20} & \textbf{1.39} & \textbf{0.695} & \textbf{15} & \textbf{sweet spot}\\
0.30 & 1.59 & 0.777 & 10 & comfortable\\
0.50 & 1.98 & 0.863 & 6 & conservative\\
1.00 & 2.96 & 0.941 & 3 & \\
\bottomrule
\end{tabular}
\end{table}

\section{Photon Flux and Average Power}
\label{sec:flux}

The Compton flux is
\begin{equation}
  \dot N_\gamma=\frac{\Ne\,\Nph\,\sigmaT}{4\pi\sigma_\mathrm{eff}^2}\,\frev ,
  \label{eq:flux}
\end{equation}
with $\sigmaT=6.65\times10^{-29}$~m$^2$ and $\sigma_\mathrm{eff}^2=\sigma_e^2+\sigma_\mathrm{ph}^2$.
For $\Ne=5\times10^{10}$ (and $\frev=122$~MHz), a stored laser energy of 1~mJ at 600~nm
($\Nph\approx3\times10^{15}$) and $\sigma_e=\sigma_\mathrm{ph}=10~\si{\micro\meter}$,
Eq.~\eqref{eq:flux} gives $\dot N_\gamma\approx5\times10^{14}$~ph/s
and $P_\gamma\approx31$~mW at 386~eV.
Table~\ref{tab:sensitivity} shows the sensitivities. A pessimistic case (100~mA, 20~\si{\micro\meter} spots)
yields $\sim10^{13}$~ph/s (0.6~mW), an optimistic case (1~A, 5~\si{\micro\meter},
10~mJ stored) $\sim2\times10^{16}$~ph/s (1.2~W).
Hourglass effects, which depend on the bunch length and the beta function at the IP, are discussed in Sec.~\ref{sec:ip} and are not included here.
A single interaction point is assumed; additional IPs would each need a separate electron focus and would enlarge the ring.
The conservative 100~mA baseline gives $\sim5\times10^{13}$~ph/s ($\sim$3~mW), still
competitive with existing compact sources in photon number.
The natural bandwidth is $\Delta\xg/\xg\approx1/\gamma\approx15\%$; multilayer
monochromatization to $\sim$1\% reduces the flux by about a factor of 15.

\begin{table}[t]
\centering
\caption{Sensitivity of the flux (central $5\times10^{14}$~ph/s).}
\label{tab:sensitivity}
\begin{tabular}{lll}
\toprule
Parameter & Variation & Flux\\
\midrule
Ring current & 10~A / 100~mA & $\times10$ / $\div10$\\
Stored laser energy & 10~mJ & $\times10$\\
IP spot size $\sigma$ & 5 / 20~\si{\micro\meter} & $\times4$ / $\div4$\\
\bottomrule
\end{tabular}
\end{table}

\section{Beam Size at the IP and the Hourglass Effect}
\label{sec:ip}

The flux estimate of Sec.~\ref{sec:flux} assumes 10~\si{\micro\meter} electron and photon spot sizes at the IP.
The 2D EPOCH runs allow a first estimate of what this requires. For electrons within 200~mrad of the axis
and in the 0.15--0.25~MeV window, the rms size at the exit probe is $\sigma_y\approx3$--6~\si{\micro\meter} and the rms angle is $\sigma_{y'}\approx90$--130~mrad
(cases of Table~\ref{tab:runs} and $10^{20}$~cm$^{-3}$, $L=25$~\si{\micro\meter}), giving a normalized rms emittance
$\varepsilon_n=\beta\gamma\,\varepsilon\approx0.5$~mm\,mrad ($\beta\gamma\approx0.95$) with little dependence on the case; the 1--1.5~MeV electrons of the demonstrator case
($10^{20}$~cm$^{-3}$, 50~\si{\micro\meter} ramp) give $\varepsilon_n\approx1.5$~mm\,mrad. This is a lower bound: it comes from a 2D simulation, from a source that is cut at 200~mrad,
and it ignores capture aberrations, space charge, RF-induced dilution and IBS.

At 3~MeV ($\beta\gamma=6.8$) the geometric emittance is then $\varepsilon\approx7\times10^{-8}$~m\,rad, and a spot of size $\sigma$ at the IP requires
\begin{equation}
 \beta^*=\frac{\sigma^2}{\varepsilon}=\frac{\beta\gamma\,\sigma^2}{\varepsilon_n}\approx1.4~\mathrm{mm}\quad(\sigma=10~\si{\micro\meter}),
\end{equation}
or 0.34~mm for $\sigma=5$~\si{\micro\meter} and 5.4~mm for 20~\si{\micro\meter}. The corresponding convergence is $\sigma'=\sigma/\beta^*\approx7$~mrad.
The laser focus has a similar Rayleigh range, $z_R=\pi w_0^2/\lambda\approx2$~mm for $w_0=2\sigma=20$~\si{\micro\meter}.

Because $\beta^*$ is only about a millimeter, the electron bunch must be about as short as $\beta^*$ (a few ps) for the whole bunch to collide near the focus.
If the bunch is longer than $\beta^*$, the spot size grows along the bunch and only the part within $\sim\beta^*$ of the focus contributes at full rate (the hourglass effect),
so the flux is reduced roughly by $\beta^*/\sigma_z$. The bunch in the ring is set by the RF bunching, and the accumulated bunch is a fraction of the RF half-wavelength (a few cm at 1.3~GHz).
With $\sigma_z\sim1$--3~cm this would cut the flux of Sec.~\ref{sec:flux} by about an order of magnitude, so that shorter bunches are needed.
In a ring the bunch length scales as $\sigma_z\propto\sqrt{\alpha_c}\,\sigma_\delta$ for a given RF system, where $\alpha_c$ is the momentum compaction and $\sigma_\delta$ the energy spread;
a ring with small or tuned $\alpha_c$ (or a bunch-compression insertion before the IP) is therefore part of the design, with the first estimate of the required $\sigma_z\lesssim1$~mm.
Shorter bunches raise the linear charge density, which tightens the disturbance limit of Sec.~\ref{sec:discussion} and the IBS and space-charge limits, so $\sigma_z$, $\beta^*$ and current have to be optimized together.
Lattice work with tracking from the injection point to the IP is needed, and the flux values of Table~\ref{tab:sensitivity} should be read as limits for an ideal bunch overlap.

\section{Hard X-ray Upgrade Path}
\label{sec:hxr}

Hard X-rays are not excluded by the concept; they require only more SRF cells.
With the same 600~nm laser, $\xg\approx4\gamma^2E_\mathrm{laser}$ gives
20~keV at $\ee\approx25$~MeV, 50~keV at $\ee\approx39$~MeV, and 100~keV at
$\ee\approx56$~MeV ($\gamma\approx110$), i.e.\ roughly 25--56 \nb{} cells at 1~MeV/cell
(the water-window design has 3).
The architecture, ring topology and LWFA injector are retained, and
only the cryomodule grows. At this stage the injection energy would be
$\sim$0.5--1~MeV and the ratio $R\approx56$ for 1~MeV injection.
The footprint grows to $\sim$10--20~m$^2$, still well below ThomX, and shielding for
$\sim$50~MeV electrons is a significant consideration for a university laboratory,
though not an issue for a national laboratory.
The flux range quoted for this stage (Table~\ref{tab:comparison}) is a preliminary estimate
that has not yet been derived independently of the water-window one.

\subsection{Comparison with other compact Compton sources}
Table~\ref{tab:comparison} compares the concept with operating machines.
ThomX (IJCLab, Orsay) is a 50--70~MeV, 18~m ring with a photoinjector and a 50~MeV linac;
it has demonstrated $10^{10}$~ph/s at 45~keV, with a design goal of $10^{13}$~ph/s~\cite{ThomX2025}.
MuCLS (Munich) uses a small storage ring and produces 15--35~keV X-rays at $\sim10^{11}$~ph/s~\cite{Eggl2016}.
The commercial Lyncean Compact Light Source is a small-room-sized system with a compact storage ring; it uses 25--45~MeV electrons and produces tunable 8--35~keV X-rays~\cite{Lyncean2015,Lyncean2017}.
(Values are over the full bandwidth; Lyncean and footprint values are approximate.)
ThomX's experience gives lessons directly relevant here: ring-circumference and fringe-field effects,
laser--ring synchronization (jitter $\lesssim$100~fs), the absence of radiation damping on the 20~ms
timescale, and ion, CSR and IBS effects.

\begin{table*}[t]
\centering
\caption{Comparison of compact Compton sources. Flux over full bandwidth.}
\label{tab:comparison}
\scriptsize
\setlength{\tabcolsep}{3pt}
\begin{tabularx}{\textwidth}{@{}>{\raggedright\arraybackslash}X>{\raggedright\arraybackslash}X>{\raggedright\arraybackslash}X>{\raggedright\arraybackslash}X>{\raggedright\arraybackslash}X>{\raggedright\arraybackslash}X>{\raggedright\arraybackslash}X@{}}
\toprule
Source & $E_e$ & X-ray energy & Flux (ph/s) & Footprint & Injector & Status\\
\midrule
ThomX & 50--70~MeV & 45--90~keV & $10^{10}$ (now); $10^{13}$ (design) & $\sim$100~m$^2$ & photoinjector + linac & commissioning\\
Lyncean CLS & 25--45~MeV & 8--35~keV & $\sim10^{10}$--$10^{11}$ & $\sim$6~m$^2$ & photoinjector + linac & commercial\\
MuCLS & $\sim$45~MeV & 15--35~keV & $\sim10^{11}$ & $\sim$15~m$^2$ & microtron & operating (2016)\\
This work (water window) & 3~MeV & 386~eV (3.2~nm) & $10^{13}$--$2\times10^{16}$ (est.) & $\sim$2--4~m$^2$ & LWFA + energy recovery & conceptual\\
This work (hard X-ray) & 25--56~MeV & 20--100~keV & $10^{13}$--$2\times10^{16}$ (prelim.) & $\sim$10--20~m$^2$ & LWFA + ER & upgrade path\\
\bottomrule
\end{tabularx}
\end{table*}

\section{Open Questions and Development Path}
\label{sec:discussion}

\subsection{Ring current}
Whether LWFA top-up can sustain 100~mA--1~A is the dominant uncertainty.
Lifetime is limited by IBS, residual gas, and Compton recoil
($\Delta p/p=\xg/\ee\approx0.013\%$ per event).
The stored charge is $Q=I\,T_\mathrm{rev}\approx8$~nC at 1~A (0.8~nC at 100~mA).
For a beam lifetime $\tau$ and a charge $Q_\mathrm{cap}$ captured per LWFA shot (inside the energy and angular acceptance),
top-up requires $f_\mathrm{rep}=Q/(\tau Q_\mathrm{cap})$.
The charge captured per shot is taken from the PIC estimates of Sec.~\ref{sec:spectrum}:
$Q_\mathrm{cap}\approx0.02$--0.5~pC at $n_e\sim3\times10^{19}$~cm$^{-3}$ (about 2~pC with a 35--50~\si{\micro\meter} exit ramp) and 0.4--3~pC at $10^{20}$~cm$^{-3}$, for the narrow 20~keV window;
a wider window would raise these by a factor of a few.
The lifetime is a design goal driving the vacuum and gas-jet requirements (Sec.~\ref{sec:gas}).
With the wider $\pm50$~keV window, $Q_\mathrm{cap}$ reaches 3--16~pC (Table~\ref{tab:runs}), i.e.\ below 1~kHz at 1~A.
Table~\ref{tab:rep} gives $f_\mathrm{rep}$ and the average power of a 35~mJ driver for $\tau=3$~s.
At 1~A the low-charge cases need 15--43~kHz (0.5--1.5~kW), beyond present high-repetition-rate LWFA~\cite{Maier2020},
while 100~mA needs 1.5--4~kHz (50--150~W) and the $\sim$3~pC case is comfortable (kHz-scale or lower).
Ampere-scale current thus depends on charge captured per shot, acceptance window and lifetime together, and
is the central open question of the concept.

\begin{table}[t]
\centering
\caption{Top-up repetition rate and average power of a 35~mJ driver for $\tau=3$~s and different captured charges per shot.}
\label{tab:rep}
\begin{tabular}{lcccc}
\toprule
 & \multicolumn{2}{c}{1~A} & \multicolumn{2}{c}{100~mA}\\
$Q_\mathrm{cap}$ per shot & $f_\mathrm{rep}$ & Laser power & $f_\mathrm{rep}$ & Laser power\\
\midrule
0.064~pC & 43~kHz & 1.5~kW & 4.3~kHz & 149~W\\
0.18~pC & 15~kHz & 530~W & 1.5~kHz & 53~W\\
0.41~pC & 6.6~kHz & 230~W & 0.66~kHz & 23~W\\
2.3~pC & 1.2~kHz & 42~W & 0.12~kHz & 4~W\\
3.2~pC & 0.9~kHz & 30~W & 0.09~kHz & 3~W\\
\bottomrule
\end{tabular}
\end{table}

\subsection{Disturbance of the accumulated bunch}
The SRF cavities also bunch the beam, so the accumulated bunch occupies a fraction of the RF half-wavelength (a few cm).
A fresh LWFA injection into this long bunch is short longitudinally, but the laser and plasma fields act on the already accumulated electrons
at the same location and may disturb or scatter them. Only a small fraction of the bunch is affected per shot,
but this may limit the maximum linear density (and hence current) of the accumulated bunch.
Whether this is a real limit is unknown; it should be studied by PIC simulation of the plasma and laser fields acting on a pre-existing bunch,
and by the demonstrator below.

\subsection{Residual gas from the LWFA jet}
\label{sec:gas}
Even a pulsed jet leaves a gas background between shots that
scatters the stored beam, with lifetime $\tau_\mathrm{gas}\sim1/(n_\mathrm{gas}\sigma_\mathrm{scatter}\beta c)$.
A rough scaling from GeV storage rings, where the gas lifetime grows as $E^2$ and is of order hours at $10^{-9}$~mbar, suggests lifetimes of order a second at that pressure for 3~MeV electrons, and shorter in the 0.2~MeV arc; seconds-scale lifetimes therefore need an average pressure near or below $10^{-9}$~mbar around the ring. This needs a gas-density profile and vacuum model; mitigations include
differential pumping, capillary or thin-slit jets, and cryogenic pumping near the jet.

\subsection{Non-captured electrons and shielding}
\label{sec:collimation}
As Fig.~\ref{fig:spectrum} indicates, most LWFA electrons are outside the
ring acceptance and, with broad energies and large divergence (hundreds of mrad at sub-MeV, with MeV charge at $10^{20}$~cm$^{-3}$), must be
intercepted near the jet before completing a turn.
The collimator or dump must handle energies from zero to several MeV, survive the
power deposition, and limit secondary radiation; this is an early engineering requirement
that may constrain the ring layout. The low energy ($<$10~MeV) of the water-window design
keeps shielding manageable.

\subsection{Other items}
Ring lattice (circumference, tune, momentum compaction, IP $\beta^*$),
IBS growth at 3~MeV, laser-cavity finesse ($10^4$--$10^5$, i.e.\ tens to hundreds of mJ stored),
and ring--laser synchronization remain to be studied; MAD-X/Elegant lattice work and
3D PIC simulation and tracking of the injector are the next steps.

\subsection{Other photon energies}
Since 13.5~nm is the wavelength of EUV lithography, a natural question is whether the same architecture could serve it.
A 13.5~nm EUV source via Compton scattering would need $\gamma\approx3$ and would fall far short of the
hundreds of watts required for lithography.
Incoherent wiggler radiation at 13.5~nm needs 250--550~MeV electrons and delivers
$\sim$2~W in band at best. The soft X-ray/water-window regime and the hard X-ray upgrade are therefore the
natural applications of this architecture.

\subsection{Staged development}
A simpler first step is a demonstrator based on the single-cell dual-axis \nb{} cavity already demonstrated at ODU/JLab, dressed in a cryostat.
With $\sim$1--1.5~MeV gain, laser and plasma are tuned for 1--1.5~MeV electrons;
in the PIC scan the best case ($10^{20}$~cm$^{-3}$, $L=25$~\si{\micro\meter}, 50~\si{\micro\meter} exit ramp) gives $\sim$10~pC per shot at 1--1.5~MeV within $\pm200$~mrad (rms $\sim$190~mrad),
uncertain by a factor 2--3 with the spectrum extending to $\sim$12~MeV, so energy collimation is needed (Fig.~\ref{fig:spectrum2}b). These electrons are more directional than those at 0.2~MeV (190--410 versus 520--710~mrad). so the energy-recovery ratio is only $\sim$2 (top energy $\sim$2--3~MeV),
the injected electrons are nearly relativistic, more directional and easier to capture. From the $\gamma^2$ scaling,
photons would be $\sim$200--390~eV, still soft X-rays. Bunch accumulation, the LWFA--SRF interaction, collision with the laser in the Compton cavity and the
disturbance question above can all be tested. The concept is then extended to multi-cell dual-axis cavities with larger recovery ratio and lower injection energy.
Full sequence:
(1)~LWFA electron source at 1--1.5~MeV with single-cell dual-axis cavity demonstrator and Compton cavity;
(2)~LWFA sub-MeV source (0.15--0.2~MeV) with solenoid capture and further PIC;
(3)~multi-cell \nb{} twin-axis cavity with low-$\beta$ first cell at 4~K ($Q_0\gtrsim10^{10}$, gradient $\ge5$~MV/m);
(4)~ring with top-up injection, measuring lifetime, gas scattering, maximum current and collimation;
(5)~water-window source commissioning, then SRF cells for the hard X-ray extension.

\section{Conclusions}
\label{sec:conclusions}

The proposed source combines a low-energy ($\sim$0.2~MeV) LWFA electron source for top-up, energy-recovering cryocooled
\nb{} twin-axis cavities, and a compact 3~MeV accumulator ring ($C\sim2$~m) to produce
386~eV (3.2~nm) Compton photons in the water window, a regime not covered by existing compact
Compton sources. The estimated flux is $10^{13}$--$2\times10^{16}$~ph/s (0.6~mW--1.2~W), with
ring current as the dominant uncertainty. The same architecture extends to 20--100~keV
with 25--56 SRF cells. Priority studies are lattice design, 3D PIC simulation and tracking of the injector,
gas-scattering lifetime, collimation and shielding, and a \nb{} low-$\beta$ cell prototype.

The primary goal of publishing this concept, which has many open questions, is to share it with the
community, so that interested university teams can join in its collaborative development; strong interest
in developing and building it was expressed during AAC 2026.

\section*{Acknowledgements}
The author thanks J.~Delayen, G.~Krafft, S.~De~Silva, Q.~Su, B.~Terzi\'c, L.~Van~Riesen-Haupt and
M.~Yadav (Old Dominion University) and T.~Satogata and V.~Ziemann (Jefferson Lab) for
collaboration and contributions to the discussion of this concept,
and thanks A.~Zholents (ANL) and C.~Joshi (UCLA) for fruitful discussion and enthusiastic support of the
concept and collaborative ideas expressed during AAC 2026.

\section*{Declaration of generative AI and AI-assisted technologies in the manuscript preparation process}
During the preparation of this work the author used Claude AI to evaluate parameters of the design, orchestrate and analyze EPOCH simulations, and draft the manuscript.
After using this tool/service, the author reviewed and edited the content as needed and takes full responsibility for the content of the published article.


\end{document}